\documentclass[reprint,amsmath,amssymb,aps,pra,floatfix]{revtex4-2}

\usepackage{mathptmx}
\usepackage{graphicx}
\usepackage{bm}
\usepackage[hidelinks]{hyperref}

\newcommand{\ket}[1]{|#1\rangle}
\newcommand{\bra}[1]{\langle#1|}
\newcommand{\Rb}{$^{87}$Rb}
\newcommand{\sigp}{\sigma_+}
\newcommand{\sigm}{\sigma_-}

\begin{document}

\title{Selective driving of degenerate hyperfine transitions with circularly polarized microwaves}

\author{Matthew Boguslawski}
\email{matthew.boguslawski@ionq.co}
\altaffiliation[Present address: ]{IonQ, Inc., College Park, Maryland 20740, USA}
\author{Lin Xin}
\author{Maryrose Barrios}
\author{Michael S. Chapman}
\affiliation{School of Physics, Georgia Institute of Technology, Atlanta, Georgia 30332-0430, USA}

\date{\today}

\begin{abstract}
Microwave transitions between the Zeeman sublevels of the two ground hyperfine levels of alkali-metal atoms occur in frequency-degenerate pairs that are distinguished only by the polarization of the driving field. We use the circularly polarized radiation of a simple axial-mode helical antenna, together with control of the direction of the bias magnetic field, to select one member of such a pair in a Bose-Einstein condensate of \Rb. With the bias field aligned, using the atoms themselves, to the normal of the plane in which the microwave magnetic field rotates, the Rabi frequency of the blocked $\sigma_\mp$ transition is suppressed by a factor of $43.9(7)$ [$39.1(2)$ for the opposite orientation of the bias field] relative to that of the selected $\sigma_\pm$ transition, corresponding to an axial ratio of $0.40$~dB of the microwave magnetic field at the atoms. We apply this selectivity in two situations in which a linearly polarized field fails. First, we drive a resonant all-microwave $\Lambda$ transition between adjacent $F=1$ Zeeman states, transferring $99.6(1)\%$ of the population, with a residual leakage that is quantitatively accounted for by the measured polarization purity. Second, we isolate a single two-level transition at a bias field of $1.5~\mu$T with a Rabi frequency exceeding the Zeeman splitting between neighboring transitions.
\end{abstract}

\maketitle

\section{Introduction}

Coherent control of the internal state of atoms relies on electromagnetic fields spanning many orders of magnitude in wavelength. At optical wavelengths, polarization is a routine control parameter: wave plates and polarizers set the polarization of a laser beam so that selection rules permit or forbid couplings between particular sublevels. Transitions within the ground-state manifold are instead driven by radio-frequency (rf) and microwave magnetic fields, for which the atoms usually sit in the near field of a coil or within a few wavelengths of an antenna, and for which the polarization is rarely engineered. Most experiments on alkali-metal atoms use linearly polarized microwaves and rely on a bias magnetic field to separate transitions in frequency.

\begin{figure}[tb]
\centering
\includegraphics[width=\columnwidth]{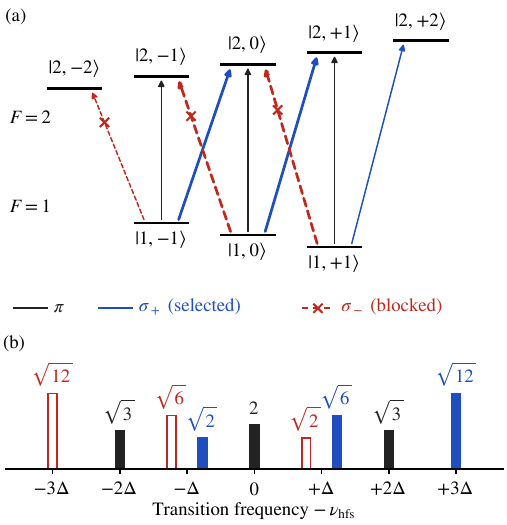}
\caption{(a) Ground-state ($5\,^2S_{1/2}$) hyperfine levels $\ket{F,m_F}$ of \Rb\ and the nine magnetic-dipole transitions between $F=1$ and $F=2$, marked by polarization: $\pi$ (black), $\sigp$ (blue, solid) and $\sigm$ (red, dashed, with a cross). For the aligned bias field (Sec.~\ref{sec:selectivity}) the field of the helical antenna drives the $\sigp$ transitions (selected), and the $\sigm$ transitions are blocked; reversing the bias field exchanges these roles. Zeeman shifts are not to scale. (b) Transition frequencies relative to the zero-field hyperfine splitting $\nu_{\rm hfs}\approx6.835$~GHz, in units of the linear Zeeman shift $\Delta\approx(7.0~{\rm kHz}/\mu{\rm T})\,B_0$. The height of each line and the number above it give the magnitude of the matrix element of Eq.~(\ref{eq:me}) in units of $1/4$; the blocked $\sigm$ transitions are drawn as open bars. The lines at $\pm\Delta$ each consist of a degenerate $\sigp$/$\sigm$ pair (heavy arrows in (a)), whose matrix elements differ by a factor of $\sqrt3$.}
\label{fig:levels}
\end{figure}

Frequency selectivity alone is not always sufficient. In the $F=1$ and $F=2$ ground hyperfine levels of \Rb\ (Fig.~\ref{fig:levels}), the Land\'e factors are equal and opposite, $g_{F=2}=-g_{F=1}=1/2$, so that at low field the transition $\ket{1,m}\rightarrow\ket{2,m+1}$ is degenerate with $\ket{1,m+1}\rightarrow\ket{2,m}$ \cite{SteckRb87}. The two members of each pair differ only in the sign of $\Delta m_F$, that is, in the handedness of the microwave field that couples them. Such degeneracies obstruct control schemes that address a single pair of states, and they are especially restrictive for spin-1 condensates \cite{StamperKurn2013,Hamley2012}. There, arbitrary control of the three $F=1$ states is typically obtained by coupling through the $F=2$ manifold \cite{Merkel2008,Bharath2019}, which also serves as an auxiliary manifold for the readout of several spin observables at once \cite{Kunkel2019}. A second limitation appears at low bias field, where the Zeeman splitting between \emph{all} neighboring transitions becomes comparable to the Rabi frequency and frequency selectivity requires long, weak pulses.

Polarization provides a way around both limitations. Circularly polarized microwaves have a long history in microwave spectroscopy, where waveguide cells were used in the early 1950s to determine the signs of molecular and nuclear $g$ factors from the handedness of Zeeman components \cite{Townes1975,Eshbach1952RSI,Eshbach1952S33,Eshbach1952Rot}. More recently, circular polarization has been used to address spin transitions selectively in nitrogen-vacancy centers \cite{Mrozek2015,Nagata2018} and bismuth donors in silicon \cite{Yasukawa2016}. In trapped-ion hyperfine qubits, near-field microwave waveguides and electrodes with controlled relative amplitude and phase have been used to null unwanted polarization components and suppress off-resonant excitation of neighboring Zeeman transitions \cite{Shappert2013,AudeCraik2017}, and the difficulty of producing pure polarization has motivated schemes that avoid relying on it \cite{Leu2024}. Circularly polarized rf fields, likewise synthesized in the near field of phased electrodes, are used to prepare circular Rydberg states \cite{Signoles2017,Hoelzl2024}.

Interest in polarization-pure microwaves has grown sharply in recent years. Microwave shielding of ultracold polar molecules requires a predominantly circular field \cite{Karman2019}, and its demonstration \cite{Anderegg2021,Schindewolf2022}, culminating in Bose-Einstein condensation of dipolar molecules \cite{Bigagli2024,Karman2025}, has driven the development of helical and phased multi-element antennas for cold-atom apparatus \cite{Zheng2022,Yuan2023}. Microwave dressing is likewise used to tailor the strength and angular dependence of the interactions between Rydberg atoms \cite{Kurdak2025}. A common finding is that the polarization at the sample differs from the free-space polarization of the antenna, because of reflections from the vacuum chamber, and must be measured and optimized \emph{in situ}; atoms and molecules themselves serve as calibrated probes of the local polarization ellipse \cite{Bohi2010,Koepsell2017,Thiele2018}. In parallel, the use of several Zeeman and hyperfine sublevels of a single atom as a qutrit or qudit \cite{Merkel2008,Mischuck2012,Smith2013,Anderson2015,Lindon2023}, and the implementation of nonadiabatic holonomic gates in three-level systems driven by resonant microwaves \cite{Abdumalikov2013,Zu2014,Nagata2018,Ai2020}, have made the selective addressing of individual sublevel transitions a practical concern. Nonclassical states of a single large spin are of interest for quantum-enhanced sensing \cite{Chalopin2018} and for encoding error-correctable qubits \cite{Gross2021,Omanakuttan2024}, and they can be built from rotations between selected pairs of sublevels, as in the preparation of Schr\"odinger cat states of a spin-$7/2$ nucleus \cite{Yu2025}. In alkali-metal atoms such addressing has largely relied on the Zeeman splitting, which sets a lower bound on the bias field and an upper bound on the speed of the operations. Such addressing is required, for example, to shelve data qubits in other hyperfine-Zeeman states during midcircuit measurements in neutral-atom arrays \cite{Graham2023}, and antenna pairs with programmable polarization have recently been developed for hyperfine qubits in optical tweezers \cite{Willems2026}.

In this article we show that a hand-wound axial-mode helical antenna placed outside the vacuum chamber, combined with alignment of the bias field to the local polarization of the microwave field, selects between degenerate hyperfine transitions of a \Rb\ condensate with a Rabi-frequency contrast of 44. We describe an alignment procedure that uses the $\pi$-polarized clock transition as a null indicator, measure the dependence of the $\sigp$, $\sigm$ and $\pi$ Rabi frequencies on the direction of the bias field, and extract the axial ratio of the field at the atoms. We then demonstrate two applications. The first is a resonant three-level $\Lambda$ transition, driven entirely by microwaves, that couples the adjacent Zeeman states $\ket{1,0}$ and $\ket{1,-1}$ through $\ket{2,0}$. With linear polarization, this $\Lambda$ system is spoiled by a degenerate fourth level. The resonant $\Lambda$ pulse we demonstrate is the elementary operation of nonadiabatic holonomic gates \cite{Sjoqvist2012,Sjoqvist2016,Sekiguchi2017} and of tripod schemes \cite{Moller2007,Leroux2018}. The second is the isolation of a single two-level transition at a bias field of $1.5~\mu$T, where the Rabi frequency exceeds the splitting between neighboring transitions. The measurements reported here were first described in Ref.~\cite{BoguslawskiThesis}.

\section{Polarization selection rules}\label{sec:theory}

The hyperfine transitions are magnetic-dipole transitions driven by the oscillating magnetic field $\mathbf{B}_{\rm mw}(t)$ of the microwave, which couples to the electron spin $\mathbf{S}$ and, much more weakly, to the nuclear spin (Appendix~\ref{app:me}). The static bias field $\mathbf{B}_0=B_0\hat{\mathbf z}$ defines the quantization axis. We decompose the microwave field in this frame as
\begin{multline}\label{eq:Bdecomp}
\mathbf{B}_{\rm mw}(t)=B_\pi\hat{\mathbf z}\cos\omega t
+B_{+}\left(\hat{\mathbf x}\cos\omega t+\hat{\mathbf y}\sin\omega t\right)\\
+B_{-}\left(\hat{\mathbf x}\cos\omega t-\hat{\mathbf y}\sin\omega t\right),
\end{multline}
where $B_\pm$ are the amplitudes of the two counter-rotating components in the plane normal to $\mathbf{B}_0$ (relative phases are omitted since each component addresses a different transition; they matter only where two contributions to the same component interfere, as in Sec.~\ref{sec:selectivity}). In the rotating-wave approximation, a transition $\ket{1,m}\rightarrow\ket{2,m+q}$ with $q=0,\pm1$ is driven only by the component $B_q$ (with $B_{q=0}\equiv B_\pi$ and $B_{q=\pm1}\equiv B_\pm$), with resonant Rabi frequency
\begin{equation}\label{eq:Rabi}
\Omega_{m,q}=\frac{g\mu_B}{\hbar}\,B_q\,\left|\bra{2,m+q}S_q\ket{1,m}\right|,
\end{equation}
with $S_0=S_z$ and $S_{\pm1}=S_x\pm iS_y$, where $\mu_B$ is the Bohr magneton, $\mathbf S$ is in units of $\hbar$, and $g\approx2$ is the electron-spin $g$ factor with the small correction for the nuclear moment given in Appendix~\ref{app:me}. For \Rb\ (nuclear spin $I=3/2$) the matrix elements are $\sqrt{4-m^2}/4$ for the $\pi$ transitions and $\sqrt{(2\pm m)(3\pm m)}/4$ for the $\sigma_\pm$ transitions; the expressions for general $I$ are given in Appendix~\ref{app:me}. In particular, the two $\sigma$ transitions out of $\ket{1,0}$ have equal matrix elements, $\sqrt6/4$, so the ratio of their Rabi frequencies is a direct measure of $B_-/B_+$.

The two transitions at $\nu_{\rm hfs}+\Delta$, $\ket{1,0}\rightarrow\ket{2,+1}$ ($\sigp$) and $\ket{1,+1}\rightarrow\ket{2,0}$ ($\sigm$), are degenerate to first order in $B_0$, as are the two transitions at $\nu_{\rm hfs}-\Delta$; the same structure occurs for any nuclear spin (Appendix~\ref{app:me}). The matrix elements of the two members of each pair differ by a factor of $\sqrt3$ [Fig.~\ref{fig:levels}(b)], and the weaker one can be driven cleanly only if the field component that drives the stronger one is suppressed. The nuclear moment lifts the degeneracy only slightly: the members of a pair are separated by $2|g_I|\mu_BB_0/h=28~{\rm Hz}/\mu{\rm T}$, where $g_I$ is the nuclear $g$ factor; this is $0.56$~kHz at the bias field of $20~\mu$T used below and is not resolved by the Rabi frequencies and pulse lengths of the experiments. A linearly polarized field normal to $\mathbf B_0$ has $B_+=B_-$ and drives both members of each pair. A field with $B_-=0$ drives only one.

\begin{figure}[tb]
\centering
\includegraphics[width=\columnwidth]{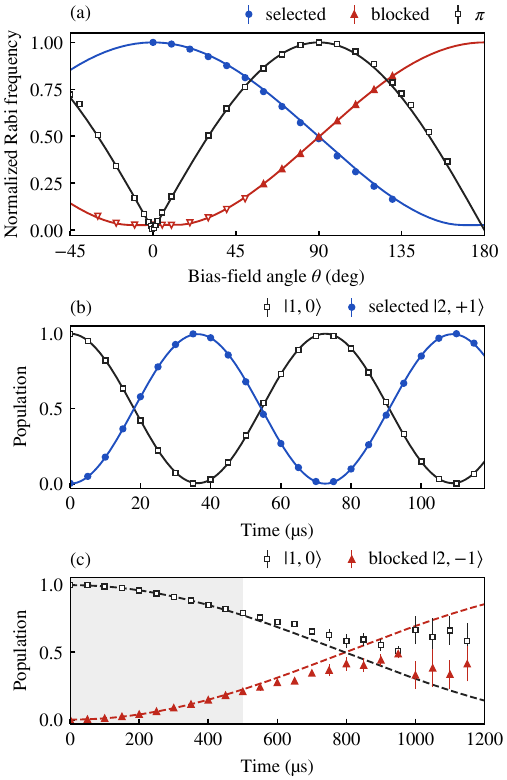}
\caption{(a) Rabi frequencies of the selected $\sigma$ transition (circles), the blocked $\sigma$ transition (triangles) and the $\pi$ transition (squares) out of $\ket{1,0}$ driven by the helical antenna, as a function of the angle $\theta$ between the bias field and the clock-null direction. Circles and filled triangles: bias field of $7.5~\mu$T, oriented to select $\sigp$ at $\theta=0$. Open triangles: blocked transition at $20~\mu$T in the opposite orientation, which selects $\sigm$. Squares: $20~\mu$T, reduced microwave power. Each $\sigma$ data set is normalized to its selected Rabi frequency at $\theta=0$ and the $\pi$ data to their own maximum. Error bars are the uncertainties of the fitted Rabi frequencies and are mostly smaller than the markers. Curves are Eq.~(\ref{eq:ellangles}) with $\epsilon=0.0275$ and the fitted phase $\chi=102(4)^\circ$ (Appendix~\ref{app:align}). (b) Rabi oscillation at $\theta=0$ on the selected transition $\ket{1,0}\rightarrow\ket{2,+1}$. (c) Evolution at the same microwave power on the blocked transition $\ket{1,0}\rightarrow\ket{2,-1}$. Curves in (b) and (c) are fits; in (c) only the shaded interval is fitted and the curve is extrapolated beyond it. Error bars are one standard deviation.}
\label{fig:angle}
\end{figure}

At a given point, the magnetic field of any monochromatic wave, whatever its spatial structure, traces an ellipse in a plane; we denote the unit normal of this plane by $\hat{\mathbf n}$. For a single plane wave $\hat{\mathbf n}$ coincides with the propagation direction $\hat{\mathbf k}$, but in an apparatus with reflecting surfaces, where the field is a superposition of waves with different $\hat{\mathbf k}$, it need not coincide with any of them. Consider first a field that is circular in this plane, with rotating amplitude $B'$, and let $\theta$ be the angle between $\hat{\mathbf n}$ and $\mathbf B_0$. Projecting onto the atomic frame gives
\begin{equation}\label{eq:angles}
B_+=B'\cos^2\tfrac{\theta}{2},\quad B_-=B'\sin^2\tfrac{\theta}{2},\quad B_\pi=B'\,|\sin\theta| .
\end{equation}
This dependence, which is that of a spin-1 object under rotation (Appendix~\ref{app:me}), is measured in Sec.~\ref{sec:selectivity} [Fig.~\ref{fig:angle}(a)]. At $\theta=0$ only $\sigp$ transitions are driven; reversing the bias field ($\theta=180^\circ$) selects $\sigm$ transitions with the same antenna. Two features of Eq.~(\ref{eq:angles}) are important in practice. First, near alignment the unwanted circular component grows only quadratically, $B_-/B_+\simeq\theta^2/4$, whereas the $\pi$ component grows linearly, $B_\pi/B_+\simeq\theta$. The $\pi$-polarized clock transition $\ket{1,0}\rightarrow\ket{2,0}$, with Rabi frequency $\Omega_{\rm clock}=(g\mu_B B'/2\hbar)|\sin\theta|$, therefore provides a sensitive signal for alignment, while the selectivity itself is robust: a misalignment of $1^\circ$ contributes only $B_-/B_+\approx8\times10^{-5}$. Second, the $\pi$ component, although the largest admixture for small misalignment, drives transitions that are detuned by at least $\Delta$ from the $\sigma$ transitions and is suppressed by frequency selectivity whenever $\Omega\ll\Delta$.

A real field at the atoms is elliptically polarized, with counter-rotating amplitudes $B_{\rm sel}$ and $B_{\rm blk}$ about $\hat{\mathbf n}$; these are the two components of its Jones vector in the circular basis. Aligning $\mathbf B_0$ with $\hat{\mathbf n}$ removes the $\pi$ component exactly, for any ellipticity, and leaves the in-plane ellipticity as the only source of the unwanted circular component. The major and minor axes of the ellipse are proportional to $B_{\rm sel}\pm B_{\rm blk}$, so its axial ratio and its degree of circular polarization (the normalized Stokes parameter) are
\begin{equation}\label{eq:AR}
{\rm AR}=\frac{B_{\rm sel}+B_{\rm blk}}{B_{\rm sel}-B_{\rm blk}},\qquad
\frac{S_3}{S_0}=\frac{B_{\rm sel}^2-B_{\rm blk}^2}{B_{\rm sel}^2+B_{\rm blk}^2},
\end{equation}
with ${\rm AR}_{\rm dB}=20\log_{10}{\rm AR}$. At $\theta=0$ the ratio $B_{\rm blk}/B_{\rm sel}$ is obtained directly from the ratio of the $\sigm$ and $\sigp$ Rabi frequencies out of $\ket{1,0}$ \cite{Bohi2010,Koepsell2017,Thiele2018}.

\section{Apparatus}\label{sec:apparatus}

The experiments are performed with Bose-Einstein condensates of \Rb\ containing $(2$--$6)\times10^4$ atoms, produced by all-optical evaporation in a CO$_2$-laser ($10.6~\mu$m) dipole trap \cite{Barrett2001}. A magnetic field gradient applied during evaporation prepares the condensate in $\ket{F=1,m_F=0}$. The microwave pulses are applied to the trapped condensate, about $1$~ms before it is released. State populations are measured by Stern-Gerlach separation during 19~ms of time of flight followed by fluorescence imaging. Because $g_F$ has opposite sign in the two hyperfine levels, atoms in $\ket{1,\pm1}$ and $\ket{2,\mp1}$ arrive at the same position, atoms in $\ket{2,\pm2}$ are displaced twice as far, and atoms in $\ket{1,0}$ and $\ket{2,0}$ are not separated. Imaging with repump light counts atoms in both hyperfine levels, and imaging without it counts only $F=2$; the states sharing a position are distinguished by comparing the two (Appendix~\ref{app:detection}). Fractional populations are normalized to the total atom number of each image. Before any microwave pulse, $0.1$--$0.2\%$ of the signal is registered in each of the two nominally empty regions; it sets the floor for the population measurements and is not subtracted. The image analysis and its noise are described in Appendix~\ref{app:detection}.

Three orthogonal pairs of coils control the bias magnetic field at the atoms. The ambient field is cancelled, and the coils calibrated by microwave spectroscopy of the field-sensitive transition $\ket{1,0}\rightarrow\ket{2,+1}$ (Appendix~\ref{app:field}); the residual field is $\lesssim0.1~\mu$T. A bias field of magnitude $B_0$ can then be applied in an arbitrary direction. Unless noted otherwise $B_0=20~\mu$T, for which $\Delta\approx140$~kHz.

Circularly polarized microwaves are produced by a monofilar helical antenna operated in the axial mode \cite{Kraus2002,Balanis2005,King1980}, designed for $6.835$~GHz. The helix has three turns of 18~AWG copper wire with radius $0.93$~cm and pitch $1.3$~cm, wound on a paper form and soldered to a panel-mount SMA connector at the center of a 5-cm-diameter ground plane cut from copper-clad circuit board; the design was guided by Ref.~\cite{Kraus2002} and by numerical simulation. In a bench test with a rotatable linearly polarized receiving antenna, the received power varied by 2--3~dB with analyzer angle; for comparison, the on-axis axial ratio expected for an ideal $n$-turn axial-mode helix is $(2n+1)/2n$ \cite{Kraus2002}, or $1.3$~dB for $n=3$. The antenna sits outside the vacuum chamber, $20$~cm from the atoms, and radiates toward them through a 6-in. borosilicate viewport. A second, linearly polarized field is available from a broadband log-periodic printed antenna (WA5VJB) mounted at an angle to the bias field; its polarization at the atoms was not characterized (see Sec.~\ref{sec:lambda}). Each antenna has an independent microwave chain consisting of a synthesizer, a frequency doubler, a fast switch placed before the doubler, and an amplifier with up to 4~W of output. The two switches are triggered simultaneously when both fields are applied. With the helical antenna, the maximum Rabi frequency on the $\ket{1,0}\rightarrow\ket{2,\pm1}$ transitions is about 14~kHz.

\section{Polarization selectivity}\label{sec:selectivity}

\subsection{Alignment and angular dependence}

The bias field is aligned to the normal $\hat{\mathbf n}$ of the polarization plane of the helical-antenna field using the atoms. The clock transition is driven with the helical antenna and the direction of $\mathbf B_0$ is varied at fixed magnitude to minimize the clock Rabi frequency [Eq.~(\ref{eq:angles})]. This is the microwave analog of crossing a polarizer: the $\pi$ transition acts as a linear analyzer for the projection of the rotating field onto $\mathbf B_0$. Within about $1^\circ$ of the minimum the oscillation no longer reaches full contrast, and the final adjustment is made by minimizing the population transferred to $\ket{2,0}$ in a fixed pulse of a few milliseconds; at the optimum, 1--2\% of the atoms are transferred after 3~ms. The smallest clock Rabi frequency measured in a scan through the minimum is about $50$~Hz, measured $0.5^\circ$ from the null, compared with $5.9$~kHz at $\theta=90^\circ$ (Appendix~\ref{app:align}), and the alignment is reproducible to better than $1^\circ$.

The direction found in this way is not the axis of the antenna. With the helix pointed at the atoms, the clock null occurred with the bias field tilted by approximately $50^\circ$ from the helix axis, where the orientation of the antenna relative to the bias coils was determined only approximately, by inspection. At $20$~cm, or $4.6$ wavelengths, the atoms are in the far field of the antenna, so this tilt is not a property of the antenna itself. We attribute it to reflection and diffraction of the microwave field by the structures that surround the atoms: the metal vacuum chamber, which has an inner radius of $6.1$~cm ($1.4$ wavelengths), the lenses and ceramic lens mounts inside it, the nearest of which are less than one wavelength from the atoms \cite{BoguslawskiThesis}, and, farther away, the magnetic-field coils, the optical mounts and the optical table. The field at the atoms is therefore a superposition of waves with different propagation directions. As discussed in Sec.~\ref{sec:theory}, this does not prevent polarization selection: the atoms locate the normal of the local polarization ellipse, and the selectivity is then determined by the ellipticity within that plane. This ellipticity is a property of the total field at the atoms, to which all of these structures contribute, and not of the antenna alone, however pure the polarization that it radiates. It can be expected to depend on the positions of the antenna and of the atoms on the scale of the wavelength. In our geometry we find it to be small. Where it is not, microwave absorber placed beyond the chamber, opposite the antenna, and over nearby metal surfaces could be used to suppress the reflected waves.

Figure~\ref{fig:angle}(a) shows the Rabi frequencies of the selected transition $\ket{1,0}\rightarrow\ket{2,+1}$, of the blocked transition $\ket{1,0}\rightarrow\ket{2,-1}$ and of the clock transition as the bias field is rotated away from the aligned direction. Each point is obtained from a fit to a Rabi oscillation. The $\sigma$ data shown with filled symbols were taken at $7.5~\mu$T, where the blocked transition was measured for $\theta\geq60^\circ$, and the clock data at $20~\mu$T with the output power of the synthesizer reduced by approximately 6~dB; the $\sigma$ data are therefore normalized to the maximum Rabi frequency of the selected transition and the clock data to their own maximum. The data follow Eq.~(\ref{eq:angles}) over the full range, with the origin of the angle axis fixed by the clock-null alignment. At large angles the selected transition lies below the curve by up to $0.015$ in the normalized units of the figure, which is consistent with the calibration accuracy of the bias-field direction.

Near $\theta=0$ the blocked transition departs from Eq.~(\ref{eq:angles}): its normalized Rabi frequency does not fall to zero as $\sin^2(\theta/2)$ but levels off at $0.026$--$0.028$. This region was measured in finer steps at $20~\mu$T with the bias field in the opposite orientation, in which $\sigm$ is selected and $\sigp$ is blocked (open triangles). The floor is due to the residual ellipticity of the field and not to misalignment. Two contributions drive the blocked transition. The first is the projection of the selected rotating component onto the blocked polarization, which appears when the bias field is tilted and grows as $\sin^2(\theta/2)$. The second is the counter-rotating component that the field contains even at $\theta=0$; it contributes $\epsilon\cos^2(\theta/2)$, where $\epsilon=B_{\rm blk}/B_{\rm sel}$ at $\theta=0$, here $0.0275$. The two add coherently, with a relative phase $\chi$ that is set by the orientation of the polarization ellipse with respect to the axis about which the bias field is tilted [Appendix~\ref{app:align}, Eq.~(\ref{eq:ellangles})]. With $\epsilon$ fixed at its measured value, a fit to the open triangles gives $\chi=102(4)^\circ$, the only adjusted parameter of the curves apart from the normalization. The two contributions thus add nearly in quadrature: tilting the bias field away from the clock null does not cancel the residual coupling, and the blocked Rabi frequency stays within $5\%$ of its value at $\theta=0$ for $|\theta|\leq10^\circ$.

\subsection{Selectivity and axial ratio}

With the field aligned, we measure Rabi oscillations on the two $\sigma$ transitions out of $\ket{1,0}$ at the same microwave power [Figs.~\ref{fig:angle}(b) and \ref{fig:angle}(c)]. The selected $\sigp$ transition has $\Omega_{\sigp}/2\pi=13.765(8)$~kHz. The blocked $\sigm$ transition, driven at its own resonance frequency $\nu_{\rm hfs}-\Delta$, has $\Omega_{\sigm}/2\pi=0.314(5)$~kHz. Because dephasing from magnetic field noise becomes visible on this slow transition after about 1~ms, only the first $300$--$500~\mu$s are fitted, with the oscillation amplitude fixed to that of full transfer; the uncertainty includes the dependence on the fitted interval. Since the two matrix elements are equal,
\begin{equation}
\frac{B_{\rm blk}}{B_{\rm sel}}=\frac{\Omega_{\sigm}}{\Omega_{\sigp}}=\frac{1}{43.9(7)},
\end{equation}
that is, a suppression of the unwanted coupling by 33~dB in power. From Eq.~(\ref{eq:AR}), the axial ratio of the microwave magnetic field at the atoms is ${\rm AR}=1.047(1)$, or $0.40(1)$~dB, and its degree of circular polarization is $S_3/S_0=0.9990$.

Reversing the bias field selects the $\sigm$ transition instead. In that configuration we obtain $13.580(7)$~kHz for the selected transition and $0.347(2)$~kHz for the blocked one, a ratio of $1/39.1(2)$. The two orientations thus give similar but not identical polarization purity. The uncertainties quoted for Rabi frequencies are those of the fits; values measured on different days differ by $1$--$2\%$.

According to Eq.~(\ref{eq:angles}), the $<1^\circ$ alignment uncertainty contributes less than $10^{-4}$ to $B_{\rm blk}/B_{\rm sel}$, so the measured ratio of $0.023$ is the ellipticity of the field itself. The axial ratio at the atoms, $0.40$~dB, is better than both the bench-test value for this antenna and the $1.3$~dB expected for an ideal three-turn helix on axis. Together with the tilt of the polarization plane away from the antenna axis, this shows that the field at the atoms is not simply the free-space field of the antenna, and that the polarization purity available for a given geometry has to be established \emph{in situ}, as has also been found for microwave-shielded molecules \cite{Anderegg2021,Schindewolf2022,Yuan2023}. The alignment of the bias field to the microwave field, made with the atoms themselves, is the essential step. Had the bias field instead been set along the axis of the antenna, Eq.~(\ref{eq:angles}) gives, for the tilt found above, $B_-/B_+=\tan^2(\theta/2)\approx0.2$ in place of the measured $0.023$, together with a $\pi$ component comparable to the selected one. A few antenna positions were tried, with the bias field realigned in the same way each time. Because the procedure makes no assumption about the propagation direction, it can be applied to any antenna and any chamber; where the local ellipticity is found to be large, it may be reduced by moving the antenna, with absorber as described above, or with phase-controlled multi-element antennas \cite{Yuan2023,Willems2026}.

\section{All-microwave $\Lambda$ transition}\label{sec:lambda}

Adjacent Zeeman states of the $F=1$ level cannot be coupled as an isolated two-level system by an rf field, because the $\ket{1,-1}\leftrightarrow\ket{1,0}$ and $\ket{1,0}\leftrightarrow\ket{1,+1}$ transitions have the same polarization and the same frequency, apart from a quadratic Zeeman shift of a few hertz at $20~\mu$T; an rf field of either handedness therefore rotates the $F=1$ spin as a whole. Two adjacent states can instead be coupled through the $F=2$ level with two microwave fields. We consider the $\Lambda$ system $\ket{1,0}\leftrightarrow\ket{2,0}\leftrightarrow\ket{1,-1}$, with a $\pi$-polarized field at $\nu_{\rm hfs}$ and a $\sigp$-polarized field at $\nu_{\rm hfs}-\Delta$. The difficulty is that $\ket{1,0}\rightarrow\ket{2,-1}$ is also resonant at $\nu_{\rm hfs}-\Delta$ and is driven by the $\sigm$ component of the second field. Moreover, from Eq.~(\ref{eq:me}) its matrix element is $\sqrt3$ times larger than that of the desired $\ket{1,-1}\leftrightarrow\ket{2,0}$ leg. For a linearly polarized field ($B_+=B_-$) the unwanted coupling is therefore the stronger one and the system is a four-level chain in which, according to the model described below, the population of $\ket{1,-1}$ never exceeds $31\%$ for balanced legs.

With the helical antenna supplying the $\sigp$ field, the unwanted coupling is reduced to
\begin{equation}\label{eq:leak}
\Omega_{\rm leak}=\sqrt3\,\frac{B_{\rm blk}}{B_{\rm sel}}\,\Omega_\sigma ,
\end{equation}
where $\Omega_\sigma$ is the Rabi frequency of the $\ket{2,0}\leftrightarrow\ket{1,-1}$ leg. Because the aligned helical field has essentially no $\pi$ component, the $\pi$ field is supplied by the log-periodic antenna. The Rabi frequencies of the two legs are measured separately and balanced by adjusting the power to each antenna: the clock leg directly, and the $\sigma$ leg by first transferring the atoms to $\ket{2,0}$ with a clock $\pi$ pulse and then driving $\ket{2,0}\rightarrow\ket{1,-1}$. We obtain $\Omega_\pi/2\pi=7.92(4)$~kHz, the mean of three scans, and $\Omega_\sigma/2\pi=7.843(12)$~kHz. Driving $\ket{1,0}\rightarrow\ket{2,-1}$ with the helical field alone at the same power gives $\Omega_{\rm leak}/2\pi=0.340(5)$~kHz. On the day of this calibration the selected transition $\ket{1,0}\rightarrow\ket{2,+1}$ had a Rabi frequency of $13.786(8)$~kHz, that is $B_{\rm blk}/B_{\rm sel}=1/40.5(6)$ for the alignment of the bias field used on that day, and Eq.~(\ref{eq:leak}) gives $\Omega_{\rm leak}/2\pi=0.335(5)$~kHz, in agreement with the measurement.

\begin{figure}[tb]
\centering
\includegraphics[width=\columnwidth]{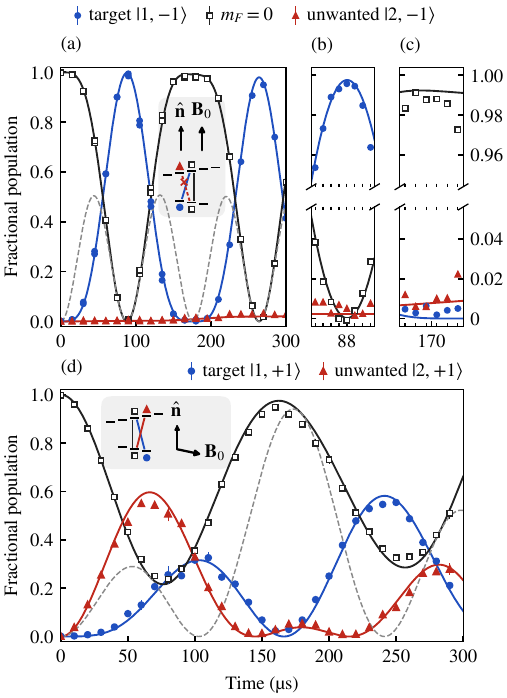}
\caption{All-microwave $\Lambda$ transition driven by a $\pi$-polarized field from the log-periodic antenna and a circularly polarized field from the helical antenna. (a) Polarization-selective case, $\ket{1,0}\rightarrow\ket{2,0}\rightarrow\ket{1,-1}$, with the bias field aligned. Symbols: measured fractional populations of the target state $\ket{1,-1}$ (circles), of the $m_F=0$ states $\ket{1,0}$ and $\ket{2,0}$ counted together (squares), and of the unwanted state $\ket{2,-1}$ (triangles). Solid curves: four-level model with independently measured Rabi frequencies (see text). Dashed curve: model population of the intermediate state $\ket{2,0}$. (b),(c) Finer scans near the times of maximum transfer and of first revival; the vertical axis is broken, and only the upper and the lower $5\%$ of the population are shown. (d) Non-selective case: the bias field is rotated by $102^\circ$ and the mirror-image system $\ket{1,0}\rightarrow\ket{2,0}\rightarrow\ket{1,+1}$ is driven, with $\ket{2,+1}$ the unwanted state. Points are the mean of two repetitions and error bars their half-difference; curves are the four-level model with fitted Rabi frequencies. Each point in (a)--(c) is a single measurement; in (a) the pulse lengths up to $180~\mu$s were measured twice. Error bars are the quadrature sum of atom shot noise and detection noise (Appendix~\ref{app:detection}) and are mostly smaller than the symbols.}
\label{fig:lambda}
\end{figure}

For resonant fields with $\Omega_\pi=\Omega_\sigma=\Omega$ and no leakage, the two fields couple only one superposition of the two $F=1$ states to $\ket{2,0}$. This is the bright state $\ket{b}=(\ket{1,0}+\ket{1,-1})/\sqrt2$, which is coupled with Rabi frequency $\sqrt2\,\Omega$. The orthogonal superposition, the dark state $\ket{d}=(\ket{1,0}-\ket{1,-1})/\sqrt2$, is not coupled by the fields and does not evolve. The target state is $\ket{1,-1}=(\ket{b}-\ket{d})/\sqrt2$, so its amplitude is the difference of the bright- and dark-state amplitudes, $[\cos(\Omega t/\sqrt2)-1]/2=-\sin^2(\Omega t/\sqrt8)$, and its population evolves as $\sin^4(\Omega t/\sqrt8)$, with complete transfer at $t_\pi=\sqrt2\pi/\Omega$, while the intermediate state $\ket{2,0}$ is transiently populated up to $50\%$. Because $\ket{2,0}$ is a stable ground-state level, this transient population causes no loss. Detuning both fields from $\ket{2,0}$ would reduce the population in this state, but at the cost of a slower transfer and, with it, a larger error from the off-resonant couplings discussed below. Figure~\ref{fig:lambda} shows the measured evolution when both fields are applied simultaneously to atoms initially in $\ket{1,0}$, after a fine optimization of the bias-field direction, the two microwave powers and the frequency of the $\sigma$ field. The curves are a four-level model: the solution of the Schr\"odinger equation for the levels $\ket{1,0}$, $\ket{2,0}$, $\ket{1,-1}$ and $\ket{2,-1}$, coupled resonantly with the three measured Rabi frequencies $\Omega_\pi$, $\Omega_\sigma$ and $\Omega_{\rm leak}$, all multiplied by a common factor of $1.018$ to match the observed period, which accounts for the re-optimization of the powers after the calibration of the legs; there are no other adjustable parameters.

The role of the polarization is seen directly when the selection is removed [Fig.~\ref{fig:lambda}(d)]. For this measurement the bias field was rotated with the coils by $102^\circ$ from $\hat{\mathbf n}$ at the same magnitude, the two legs were rebalanced, and the $\Lambda$ system $\ket{1,0}\leftrightarrow\ket{2,0}\leftrightarrow\ket{1,+1}$ was driven with the helical field at $\nu_{\rm hfs}+\Delta$, for which $\ket{2,+1}$ is the degenerate unwanted level. The unwanted level is now populated faster than the target: it holds $55\%$ of the atoms after $60$--$70~\mu$s, while the target state reaches only $33\%$ in the first cycle, comparable to the maximum of $31\%$ for a linearly polarized field. The curves are the same four-level model with the three Rabi frequencies adjusted, $\Omega_\pi/2\pi=5.01$~kHz, $\Omega_\sigma/2\pi=5.03$~kHz and $\Omega_{\rm leak}/2\pi=5.90$~kHz (rms deviation $0.02$). Their ratio $\Omega_{\rm leak}/\Omega_\sigma=1.17$ agrees with the value $\sqrt3\cot^2(\theta/2)=1.14$ expected from Eq.~(\ref{eq:angles}) and the matrix elements for a circular field at the applied angle $\theta=102^\circ$; conversely, the fitted ratio corresponds to $\theta=101^\circ$.

The maximum measured population transfer to $\ket{1,-1}$ is $99.6(1)\%$, at $t=88~\mu$s [Fig.~\ref{fig:lambda}(b)]. The uncertainty is that of a single measurement, the quadrature sum of atom shot noise and detection noise (Appendix~\ref{app:detection}). The four-level model predicts $99.8\%$ transfer at $t_\pi$, with the remaining $0.2\%$ in $\ket{2,-1}$; the $1\%$ imbalance between the two legs costs less than $10^{-3}$. Near the maximum the data lie slightly below this prediction: the five measurements between $84$ and $92~\mu$s are on average $0.1\%$ below the model curve. Over the same five measurements the signal at the position of $\ket{2,-1}$ is $0.38(10)\%$. Before the pulse it is $0.13(5)\%$, at least half of which is the wing of the populated central cloud (Appendix~\ref{app:detection}). The signal thus rises by $0.25(11)\%$ during the pulse, in agreement with the predicted leakage of $0.2\%$. As a measure of reproducibility, the pulse lengths at the turning points of the oscillation were measured a second time 8 minutes later; the two passes agree to within $0.4\%$ rms, which includes drifts of the microwave powers and of the bias field.

To separate the $\Lambda$ transfer from the limits of state preparation and detection, we compare with two-level Rabi oscillations on the transition $\ket{1,0}\rightarrow\ket{2,+1}$. Such an oscillation does not depend on the polarization purity: the only other transition at the same frequency, $\ket{1,+1}\leftrightarrow\ket{2,0}$, starts from an empty state, so that no other state is populated for either handedness of the field. The oscillation of Fig.~\ref{fig:angle}(b), with a Rabi frequency of $13.8$~kHz, transfers $99.85(5)\%$ of the population at its second maximum, $t=110~\mu$s (mean of three measurements). State preparation and detection together therefore account for less than $0.2\%$. A slower oscillation on the same transition, at $4.85$~kHz, was recorded on the day after the $\Lambda$ data with the same fine time steps as in Fig.~\ref{fig:lambda}. Its $\pi$ time of $103~\mu$s is close to the $88~\mu$s of the $\Lambda$ transfer, and it reaches $99.6(1)\%$ at its $\pi$ time and $99.5(1)\%$ at its $2\pi$ time (Appendix~\ref{app:benchmark}). The polarization-selected $\Lambda$ transfer is thus comparable to a two-level transfer of the same duration in the same apparatus, and $0.3\%$ below the fastest two-level transfer.

\begin{figure}[tb]
\centering
\includegraphics[width=\columnwidth]{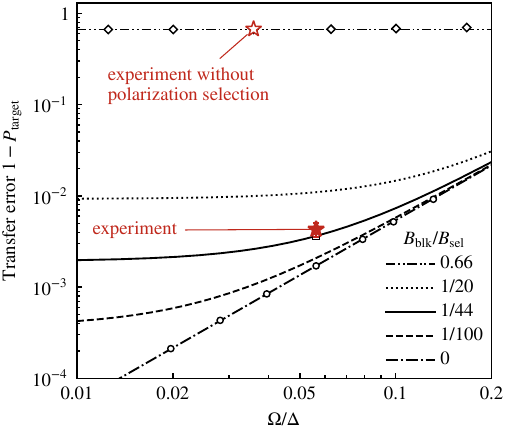}
\caption{Calculated error of the $\Lambda$ transfer as a function of the ratio of the Rabi frequency $\Omega$ of each leg to the Zeeman splitting $\Delta$, for a $\pi$-polarized clock field and several values of the polarization impurity $B_{\rm blk}/B_{\rm sel}$ of the $\sigma$ field. Curves: Eq.~(\ref{eq:budget}) with $c=0.54$. Open symbols: eight-level two-field calculations for $B_{\rm blk}/B_{\rm sel}=0$ (circles) and $1/44$ (square). Filled star: measured maximum transfer, $99.6(1)\%$. The horizontal line, the diamonds and the open star belong to the non-selective case of Fig.~\ref{fig:lambda}(d). There the bias field is at $\theta=102^\circ$, so that the circular component driving the unwanted transition is comparable to the one driving the $\Lambda$ leg, $B_{\rm blk}/B_{\rm sel}=\cot^2(\theta/2)=0.66$, and Eq.~(\ref{eq:budget}), which holds for $B_{\rm blk}\ll B_{\rm sel}$, does not apply. Horizontal line: four-level model. Diamonds: eight-level two-field calculations. Open star: measured maximum transfer in the first cycle, $33(2)\%$.}
\label{fig:budget}
\end{figure}

The four-level model used in Fig.~\ref{fig:lambda} contains only the resonant couplings, namely the two legs of the $\Lambda$ system and the degenerate unwanted transition, and so neglects the off-resonant coupling of the two fields to neighboring transitions. In the selective case at $B_0=20~\mu$T these are detuned by only $\Delta\approx18\,\Omega$, and both fields produce small residual couplings; for example, the helical field couples $\ket{1,0}$ to $\ket{2,+1}$ with Rabi frequency $\sqrt3\,\Omega$ and detuning $2\Delta$. To quantify this we integrate the Schr\"odinger equation for all eight levels with both fields, optimizing the pulse length and the frequency of the $\sigma$ field. Over the range $0.02<\Omega/\Delta<0.13$ and $B_{\rm blk}/B_{\rm sel}<0.05$ the minimum transfer error is reproduced to within $2\%$ by the sum of the two contributions,
\begin{equation}\label{eq:budget}
1-P_{\ket{1,-1}}\simeq\frac{3\pi^2}{8}\left(\frac{B_{\rm blk}}{B_{\rm sel}}\right)^{2}+c\left(\frac{\Omega}{\Delta}\right)^{2},
\end{equation}
where the numerical coefficient $c$ is obtained from the eight-level calculation described in Appendix~\ref{app:model}: $c=0.54$ for a purely $\pi$-polarized clock field (Fig.~\ref{fig:budget}). If the clock field is linearly polarized at an angle $\beta$ to the bias field, its $\sigma$ components add to the off-resonant term, and $c$ rises to $0.62$, $0.78$ and $1.25$ for $\beta=30^\circ$, $45^\circ$ and $60^\circ$. The first term is the polarization-limited error discussed above; the second is the usual price of frequency selectivity and can be reduced by increasing the bias field or decreasing the Rabi frequency. For the present parameters ($\Omega/\Delta=0.056$ and $B_{\rm blk}/B_{\rm sel}$ between $1/44$ and $1/39$, the range of the values measured in Sec.~\ref{sec:selectivity}) the two terms are equal within a factor of two, $0.19$--$0.24\%$ and $0.17$--$0.25\%$ for $\beta\le45^\circ$, and Eq.~(\ref{eq:budget}) predicts a maximum transfer of $99.5$--$99.6\%$, in agreement with the measured $99.6(1)\%$. The calculation also predicts that the optimum $\sigma$-field frequency is shifted by $100$--$200$~Hz by the ac Zeeman shifts that the two microwave fields themselves produce through these off-resonant couplings, which is why a fine optimization of the frequency can produce a lower-error population transfer. The range quoted for the second term arises because the polarization of the field from the log-periodic antenna was not characterized at the atoms: only its $\pi$ component which drives the clock transition was calibrated, and its $\sigma$ components add to the off-resonant couplings. The $0.56$~kHz splitting of the degenerate pair by the nuclear moment changes the calculated error by less than $10^{-4}$.

Because the holonomic gate discussed below is the same pulse, the same budget applies to it: for the present parameters the eight-level calculation gives an average gate fidelity of $99.6\%$ for the population-exchanging gate, with phases calibrated, rising to $99.9\%$ for $B_{\rm blk}/B_{\rm sel}=1/100$ at $40~\mu$T.

The pulse at $t_\pi$ has a simple geometric interpretation. At $t_\pi$ the bright state $\ket{b}$ has completed one full Rabi cycle through $\ket{2,0}$ and returned with a phase of $\pi$, that is, a factor of $-1$, while the dark state $\ket{d}$, which the fields do not couple, is unchanged. Within the subspace spanned by $\ket{1,0}$ and $\ket{1,-1}$ the pulse is therefore the reflection $U=1-2\ket{b}\bra{b}$, which for equal Rabi frequencies exchanges $\ket{1,0}$ and $\ket{1,-1}$. In the frame rotating with the two resonant fields the Hamiltonian is $H=(\hbar\Omega/\sqrt2)(\ket{2,0}\bra{b}+\ket{b}\bra{2,0})$: it couples $\ket{b}$ to $\ket{2,0}$ and has no matrix elements within the subspace of $\ket{1,0}$ and $\ket{1,-1}$. The mean energy of a state that starts in this subspace is therefore zero and, because the Hamiltonian is constant during the pulse, it remains zero, so no dynamical phase accumulates and this phase is purely geometric. A gate of this kind, whose action depends only on the closed path that the qubit subspace traces in state space, is called holonomic \cite{Zanardi1999}; $U$ is the nonadiabatic holonomic gate of Ref.~\cite{Sjoqvist2012}, in which the path is traversed in one Rabi cycle rather than adiabatically. In general, Rabi frequencies in the ratio $\Omega_\pi:\Omega_\sigma=\sin(\vartheta/2):\cos(\vartheta/2)\,e^{i\varphi}$ give a bright state $\ket{b}=\sin(\vartheta/2)\ket{1,0}+\cos(\vartheta/2)e^{i\varphi}\ket{1,-1}$ and hence a rotation by $\pi$ about an axis set by $\vartheta$ and $\varphi$; two such pulses compose an arbitrary single-qubit gate. Figure~\ref{fig:lambda} shows the population dynamics of this gate for $\vartheta=\pi/2$, and of two successive applications of it at the revival, realized within the ground hyperfine manifold of a neutral atom with microwaves only. We have not measured the coherence between $\ket{1,0}$ and $\ket{1,-1}$, which would be required to characterize the gate fully.

The leakage accumulates with time. At the first revival the measured population returning to the $m_F=0$ states is $99.1(1)\%$ (at $167~\mu$s), and the signal at the position of $\ket{2,-1}$, averaged over the six points of Fig.~\ref{fig:lambda}(c), is $1.1(2)\%$, that is $1.0(2)\%$ above its value before the pulse; the model values are $99.2\%$ and $0.7\%$. The polarization purity therefore accounts for the leakage observed at $t_\pi$ and, within $1.5$ standard deviations, for that at the revival, and Eq.~(\ref{eq:leak}) provides a simple estimate of the polarization-limited error of $\Lambda$-type operations in this level structure: during the transfer the amplitude of $\ket{1,0}$ is $\cos^2(\Omega t/\sqrt8)$, with a time average of $1/2$, so to lowest order the amplitude driven into the degenerate level is $\Omega_{\rm leak}t_\pi/4$ and the population lost in one transfer is $(\Omega_{\rm leak}t_\pi)^2/16=(3\pi^2/8)(B_{\rm blk}/B_{\rm sel})^2$, which is $0.2\%$ for the present antenna.

\section{Selectivity at small magnetic field}\label{sec:lowfield}

The second application concerns small bias fields, where the nine transitions of Fig.~\ref{fig:levels} crowd together. When the Rabi frequency $\Omega$ is comparable to the Zeeman splitting $\Delta$, a linearly polarized field couples $\ket{1,0}$ simultaneously to $\ket{2,-1}$, $\ket{2,0}$ and $\ket{2,+1}$, and these in turn to the other $F=1$ states. Isolating one transition by frequency then requires $\Omega\ll\Delta$, and hence long pulses, which is undesirable when the field-sensitive states dephase on a millisecond time scale. A purely $\sigp$-polarized field removes this constraint: starting from $\ket{1,0}$, it couples only to $\ket{2,+1}$, so the pair forms a closed two-level system at any bias field.

\begin{figure}[tb]
\centering
\includegraphics[width=\columnwidth]{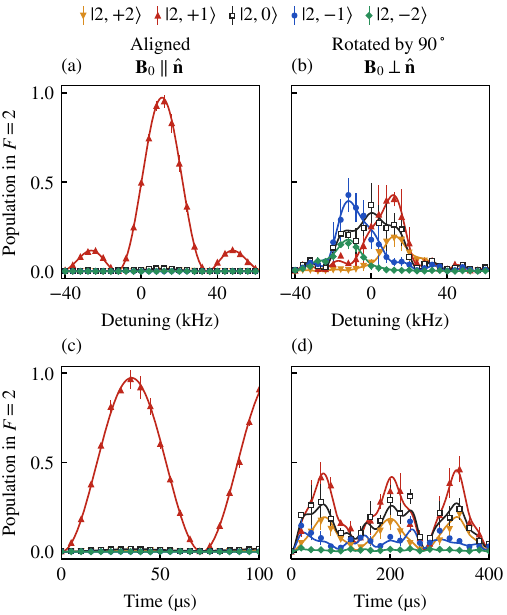}
\caption{Microwave transitions at $B_0\approx1.5~\mu$T driven by the helical antenna, starting from $\ket{1,0}$ and detected without repump light. Symbols: populations of the five Zeeman states of $F=2$, normalized to the atom number of each data set obtained from the fit, $(22$--$29)\times10^3$; points are the mean of three measurements and error bars their standard deviation. (a) Spectrum versus detuning from $\nu_{\rm hfs}$ with the bias field $\mathbf B_0$ aligned with the normal $\hat{\mathbf n}$ of the polarization plane of the microwave field, $\mathbf B_0\parallel\hat{\mathbf n}$ (pulse length $36~\mu$s). (b) Spectrum with the bias field rotated by nominally $90^\circ$, $\mathbf B_0\perp\hat{\mathbf n}$ (pulse length $70~\mu$s). (c),(d) Time evolution for the two cases with the frequency set near the $\ket{1,0}\rightarrow\ket{2,+1}$ resonance. Curves: eight-level model including a rotation of the spin before detection, fitted jointly to (a) and (c), and to (b) and (d) (see text).}
\label{fig:lowfield}
\end{figure}

We test this at a nominal bias field of $1.5~\mu$T, with images taken without repump light, so that only $F=2$ is detected and its five Zeeman states are counted separately [Fig.~\ref{fig:detection}(b)]. Figures~\ref{fig:lowfield}(a) and \ref{fig:lowfield}(b) show spectra taken with the helical antenna for two directions of a bias field of the same nominal magnitude: aligned with $\hat{\mathbf n}$, and rotated by $90^\circ$ from it. The direction of the bias field was re-optimized at this field. With the bias field aligned, the spectrum is a single power-broadened line with the sidelobes expected for a square pulse, and the time evolution on this line [Fig.~\ref{fig:lowfield}(c)] is the Rabi oscillation of a two-level system. A fit of the eight-level model (Appendix~\ref{app:model}) to both data sets, with a pulse length of $36~\mu$s and the duration scan taken on resonance, gives $\Omega/2\pi=14.10(1)$~kHz and a line center of $\Delta=10.90(3)$~kHz, corresponding to $B_0=1.56~\mu$T, so that $\Omega/\Delta=1.3$, with a $\pi$ time of $35.5~\mu$s. At the maximum of the oscillation the signals in $\ket{2,0}$ and $\ket{2,+2}$ are $1.7\%$ and $1.0\%$ of that in $\ket{2,+1}$, and no signal above background appears in $\ket{2,-1}$ or $\ket{2,-2}$. The two small signals rise and fall with the $\ket{2,+1}$ population, in a ratio close to $3\!:\!2$. This is the signature of a rotation of the spin by a small angle $\alpha$ between the microwave pulse and the Stern-Gerlach analysis, which distributes the population of $\ket{2,+1}$ over the states $\ket{2,m}$ with the probabilities $|d^{\,2}_{m,1}(\alpha)|^2$, the squared elements of the Wigner rotation matrix for $F=2$, and gives $3\alpha^2/2$ in $\ket{2,0}$ and $\alpha^2$ in $\ket{2,+2}$; a $\pi$ component of the microwave field would populate $\ket{2,0}$ only. With both effects included, the fit gives $\alpha=5.6(1)^\circ$ and a residual tilt of $\theta=3.2(3)^\circ$ between the bias field and $\hat{\mathbf n}$; at $1.5~\mu$T a residual field of $0.1~\mu$T is sufficient to tilt the quantization axis by this amount. Such a rotation is expected: within about $1$~ms after the pulse the field is switched to the configuration used for detection (a bias coil is stepped to its detection value and the Stern-Gerlach coils are switched on \cite{BoguslawskiThesis}), and at $1.5~\mu$T the spin, which precesses at only $10$~kHz, does not follow the changing direction of the field adiabatically. Consistent with this, the rotation measured for the aligned field grows as the bias field is reduced, roughly as $1/B_0^2$: it is about $6^\circ$, $12^\circ$ and $35^\circ$ at $1.5$, $1.0$ and $0.5~\mu$T, and negligible at $20~\mu$T. At small fields the selectivity thus depends as much on the accuracy with which the direction of the small bias field can be set and held as on the polarization purity of the microwave field.

With the bias field rotated, the same microwave field has $\sigp$, $\sigm$ and $\pi$ components of comparable size [Eq.~(\ref{eq:angles})]. The spectrum [Fig.~\ref{fig:lowfield}(b)] now consists of three overlapping lines, near $-\Delta$, $0$ and $+\Delta$, and in the time evolution [Fig.~\ref{fig:lowfield}(d)] up to $98\%$ of the atoms are found in $F=2$, distributed over all five Zeeman states. The curves are a fit of the same model to both data sets, with the field amplitude fixed to the value obtained for the aligned bias field, a pulse length of $70~\mu$s, and the resonant microwave frequency of the aligned configuration. 
The free parameters are the angle $\theta$ between $\hat{\mathbf n}$ and the bias field, the Zeeman splitting, the rotation angle $\alpha$, and the atom number, which sets the vertical scale because only $F=2$ is detected. The fit gives $\theta=81.9(2)^\circ$, compared with the nominal rotation of $90^\circ$, $\Delta=12.10(3)$~kHz ($B_0=1.73~\mu$T), and $\alpha=29.2(3)^\circ$. With uncertainties given by the standard error of three repetitions and a floor of 150 atoms plus $3\%$, $\chi^2$ per degree of freedom is $0.9$; without the rotation the best fit gives $9.5$. The $11\%$ difference between the field magnitudes of the two configurations corresponds to a residual field of about $0.2~\mu$T. At the fitted angle the Rabi frequencies of the three transitions out of $\ket{1,0}$ are $8.2$~kHz ($\sigp$), $6.2$~kHz ($\sigm$) and $11.1$~kHz ($\pi$). All three are comparable to $\Delta$, so no pair of levels is isolated.

To reach comparable isolation by frequency selectivity alone, the Rabi frequency would have to satisfy $\Omega\lesssim\Delta/10\approx1$~kHz, since the off-resonant transfer to a neighboring transition scales as $(\Omega/\Delta)^2$. At $1.5~\mu$T the circularly polarized field thus allows a transfer more than ten times faster than is possible with linear polarization at the same error.

\section{Conclusion}\label{sec:conclusion}

We have shown that a simple helical antenna outside the vacuum chamber selects between frequency-degenerate hyperfine transitions of \Rb\ once the bias field is aligned with the local polarization of the microwave field, which is done by rotating the bias field until the antenna no longer drives the clock transition. The Rabi-frequency contrast between the selected and the blocked transition is $43.9(7)$ [$39.1(2)$ for the opposite orientation], corresponding to an axial ratio of $0.40$~dB at the atoms. The alignment does not require the propagation direction to be known, which matters in practice: in our apparatus the normal of the polarization plane at the atoms is far from the antenna axis, and the bias field had to be aligned to it \emph{in situ}. The selectivity is first-order insensitive to the alignment angle and is limited by the ellipticity of the field. We used it to drive a resonant all-microwave $\Lambda$ transition between adjacent $F=1$ Zeeman states with $99.6(1)\%$ population transfer, with a residual leakage that follows from the measured polarization purity and the ratio of the relevant matrix elements, and to drive a single transition out of a set that is not resolved in frequency, at $1.5~\mu$T, with a Rabi frequency larger than the Zeeman splitting.

Equation~(\ref{eq:budget}) summarizes what is required of such an operation in general: the polarization impurity enters as $(3\pi^2/8)(B_{\rm blk}/B_{\rm sel})^2$ and the finite Zeeman splitting as $c\,(\Omega/\Delta)^2$, so that each contribution falls to $10^{-3}$ for an amplitude ratio of about $1/60$ and for $\Omega/\Delta\approx0.04$, both within reach of the antenna designs now in use for molecular experiments \cite{Yuan2023}. The $\Lambda$ coupling demonstrated here can be extended, by controlling the relative amplitude and phase of the two microwave fields, to arbitrary nonadiabatic holonomic rotations between two $F=1$ states \cite{Sjoqvist2012,Sjoqvist2016}; with a second helical antenna of opposite handedness, or with phase-controlled multi-element antennas \cite{Yuan2023}, the same approach gives independent access to all nine transitions of Fig.~\ref{fig:levels}. The level structure exploited here is common to the ground states of the other alkali-metal atoms \cite{SteckNa,SteckCs} and to hyperfine qubits in trapped ions and in neutral-atom arrays \cite{Graham2023,Willems2026}, where polarization selectivity can replace frequency selectivity and so permit faster operations at small magnetic fields. Polarization-pure fields should also benefit off-resonant microwave dressing, both of spinor condensates \cite{Gerbier2006,Zhao2014}, where the shifts of the individual Zeeman states depend on the polarization components of the dressing field, and of Rydberg atoms \cite{Kurdak2025}.

\begin{acknowledgments}
We thank H.~M.~Bharath, who built the science chamber together with M.~Boguslawski. This work was supported by the National Science Foundation under Grant No.~PHY-1806315. 
\end{acknowledgments}

\section*{Author contributions}
M.~Boguslawski developed and maintained the apparatus, built the helical antenna, performed the measurements, analyzed the data, and wrote the manuscript. L.~Xin and M.~Barrios contributed to the measurements of the $\Lambda$ transition. M.~S.~Chapman supervised the project, guided the experiments and the interpretation of the results, and acquired the funding. All authors discussed the results and reviewed the manuscript.

\section*{Data availability}
The data that support the findings of this article are openly available \cite{DataRelease}.
The record contains the raw images of all measurements shown, the reduced data, and the code that produces each figure from them.

\appendix

\section{Matrix elements and rotation of the polarization}\label{app:me}

The microwave magnetic field couples to the electron spin $\mathbf{S}$ and the nuclear spin $\mathbf{I}$,
\begin{equation}\label{eq:H}
H_{\rm mw}=\mu_B\left(g_s\mathbf{S}+g_I\mathbf{I}\right)\cdot\mathbf{B}_{\rm mw}(t),
\end{equation}
where $g_s\approx2$ and $g_I$ are the electron-spin and nuclear $g$ factors, and $\mathbf S$ and $\mathbf I$ are in units of $\hbar$. Since $\mathbf F=\mathbf S+\mathbf I$ has no matrix elements between the two hyperfine levels, $\bra{F_2}\mathbf I\ket{F_1}=-\bra{F_2}\mathbf S\ket{F_1}$, and the nuclear term only replaces $g_s$ by $g\equiv g_s-g_I$ in the transition amplitudes, a correction of $5\times10^{-4}$ for \Rb\ ($g_I=-0.000995$ \cite{SteckRb87}); this is the factor $g$ of Eq.~(\ref{eq:Rabi}). For the $^2S_{1/2}$ ground state ($J=1/2$) of an alkali-metal atom with nuclear spin $I$, with hyperfine levels $F_1=I-1/2$ and $F_2=I+1/2$, the matrix elements in Eq.~(\ref{eq:Rabi}) are
\begin{align}\label{eq:me}
|\bra{F_2,m}S_z\ket{F_1,m}|&=\frac{\sqrt{F_2^2-m^2}}{2I+1},\nonumber\\
|\bra{F_2,m\pm1}S_\pm\ket{F_1,m}|&=\frac{\sqrt{(F_2\pm m)(F_2\pm m+1)}}{2I+1},
\end{align}
which reduce to the expressions of Sec.~\ref{sec:theory} for $I=3/2$. Because $g_{F_2}=-g_{F_1}$ when the nuclear moment is neglected, the transitions $\ket{F_1,m}\rightarrow\ket{F_2,m+1}$ and $\ket{F_1,m+1}\rightarrow\ket{F_2,m}$ are degenerate for any $I$, and from Eq.~(\ref{eq:me}) their matrix elements are in the ratio $\sqrt{(F_2+m)(F_2+m+1)}\,/\sqrt{(F_2-m-1)(F_2-m)}$. The two members of a pair therefore generally have different strengths.

Equation~(\ref{eq:angles}) expresses the fact that the polarization of the field is a spin-1 object: in the spherical basis its components are $(\sqrt2B_+,B_\pi,\sqrt2B_-)$, and under a rotation of the quantization axis by $\theta$ a pure $\sigp$ field acquires the components given by the column $d^{\,1}_{q,+1}(\theta)=\{\cos^2\tfrac{\theta}{2},\,\sin\theta/\sqrt2,\,\sin^2\tfrac{\theta}{2}\}$ of the Wigner rotation matrix.

\section{Magnetic field calibration}\label{app:field}

The magnitude of the field at the atoms is obtained from the resonance frequency of the $\ket{1,0}\rightarrow\ket{2,+1}$ transition, which shifts by $7.0~{\rm kHz}/\mu{\rm T}$ at small fields. Each pair of coils is driven by a current source whose output current is proportional to a control voltage. For a set of control voltages $V_i$ ($i=x,y,z$), the measured field magnitudes are fitted to
\begin{equation}
B=\Big[\sum_{i=x,y,z}\Big(B_{i}^{(0)}+\frac{dB_i}{dV_i}V_i\Big)^2\Big]^{1/2},
\end{equation}
which yields the ambient field components $B_i^{(0)}$ and the coil calibrations $dB_i/dV_i$. The ambient field is cancelled to within $\pm0.1~\mu$T, and bias fields of known magnitude and direction are then applied.

\section{Clock-null alignment and angular dependence}\label{app:align}

\begin{figure}[tb]
\centering
\includegraphics[width=\columnwidth]{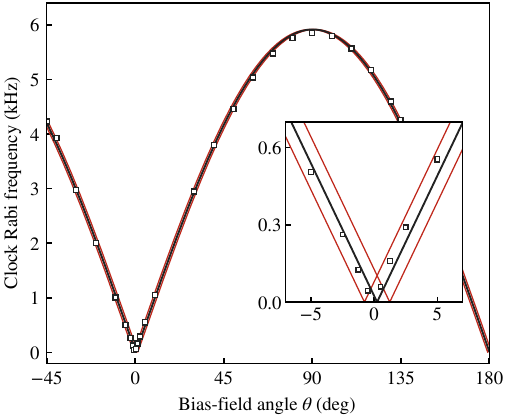}
\caption{Rabi frequency of the clock transition driven by the helical antenna versus the angle of the $20~\mu$T bias field, scanned through the null along one angular coordinate of the bias field. Black curve: fit to $|\sin(\theta-\theta_0)|$, with amplitude $5.92(2)$~kHz and $\theta_0=0.2(1)^\circ$. Red curves: the same function displaced by $\pm1^\circ$. Inset: region near the null. The smallest Rabi frequencies, $44(8)$ and $59(4)$~Hz, are measured $0.5^\circ$ on either side of the null.}
\label{fig:null}
\end{figure}

Figure~\ref{fig:null} shows the clock Rabi frequency driven by the helical antenna as one angular coordinate of the $20~\mu$T bias field is scanned through the aligned direction. The data follow $|\sin\theta|$ [Eq.~(\ref{eq:angles})]; curves displaced by $\pm1^\circ$ are shown for comparison and are clearly distinguished by the data near the null. Within about $1^\circ$ of the null the Rabi frequency is comparable to the residual detuning of the microwave field from the clock transition and the oscillation has reduced contrast; there the Rabi frequency is obtained from the oscillation frequency and the contrast, and at the null itself no oscillation is resolved.

\emph{Angular dependence with residual ellipticity.} The curves in Fig.~\ref{fig:angle}(a) include the residual counter-rotating component of the field. With the bias field at the clock null the field has, in the notation of Appendix~\ref{app:model}, the amplitude vector $\mathbf b=B'[(\hat{\mathbf x}+i\hat{\mathbf y})+\epsilon e^{i\chi}(\hat{\mathbf x}-i\hat{\mathbf y})]$: a selected rotating component of amplitude $B'$ and a counter-rotating component of amplitude $\epsilon B'$, which together describe an ellipse whose major axis makes the angle $\chi/2$ with $\hat{\mathbf x}$. Tilting the bias field by $\theta$ about $\hat{\mathbf x}$ projects each component according to Eq.~(\ref{eq:angles}), and the projections onto the same polarization add coherently,
\begin{align}\label{eq:ellangles}
B_{\rm sel}&=B'\,\bigl|\cos^2\tfrac{\theta}{2}+\epsilon e^{i\chi}\sin^2\tfrac{\theta}{2}\bigr|,\nonumber\\
B_{\rm blk}&=B'\,\bigl|\sin^2\tfrac{\theta}{2}+\epsilon e^{i\chi}\cos^2\tfrac{\theta}{2}\bigr|,\\
B_{\pi}&=B'\,|1-\epsilon e^{i\chi}|\,|\sin\theta|.\nonumber
\end{align}
In $B_{\rm blk}$ the first term is induced by the tilt and the second is the residual component. For $\chi=90^\circ$ they add in quadrature and for $\chi=0$ they add directly. For $\chi=180^\circ$, a tilt about the minor axis of the ellipse, they cancel at $\tan^2(\theta/2)=\epsilon$, where the blocked $\sigma$ component vanishes at the expense of a $\pi$ component. The $\pi$ component vanishes at $\theta=0$ for any $\epsilon$ and $\chi$. In Fig.~\ref{fig:angle}(a), $\epsilon=0.0275$ is the ratio of the Rabi frequencies of the blocked and the selected transition measured at $\theta=0$ in the $20~\mu$T data set, $378(3)$ and $13\,758$~Hz, and $\chi=102(4)^\circ$ is obtained from a fit of $B_{\rm blk}$ to the ten points of that set; the sign of $\chi$ is not determined. In Fig.~\ref{fig:angle}(a) the same two curves are also compared, without further adjustment, with the $7.5~\mu$T data (circles and filled triangles).

\section{Two-level benchmark}\label{app:benchmark}

\begin{figure}[tb]
\centering
\includegraphics[width=\columnwidth]{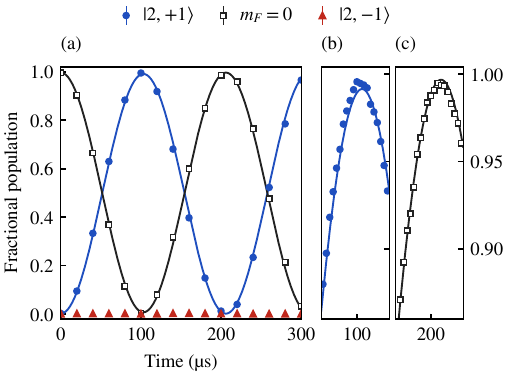}
\caption{Two-level Rabi oscillation on $\ket{1,0}\rightarrow\ket{2,+1}$ used as a benchmark for Fig.~\ref{fig:lambda}. (a) Fractional populations of $\ket{2,+1}$ (circles), of the $m_F=0$ states (squares) and at the position of $\ket{2,-1}$ (triangles). (b) Finer scan of the $\ket{2,+1}$ population near the $\pi$ time and (c) of the $m_F=0$ population near the $2\pi$ time, on an expanded vertical scale. Curves: fit of a sinusoidal oscillation to all points. Error bars are the quadrature sum of atom shot noise and detection noise (Appendix~\ref{app:detection}).}
\label{fig:benchmark}
\end{figure}

To separate the effect of polarization purity from preparation and detection errors in the $\Lambda$ experiment, a two-level Rabi oscillation on $\ket{1,0}\rightarrow\ket{2,+1}$ was recorded on the day after the $\Lambda$ data with the same fine time steps around the $\pi$ and $2\pi$ times (Fig.~\ref{fig:benchmark}), and its images were analyzed in the same way (Appendix~\ref{app:detection}). The maximum transfer is $99.6(1)\%$ at $t=100~\mu$s and the revival is $99.5(1)\%$ at $t=204~\mu$s, with single-measurement uncertainties from atom shot noise and detection noise. The signal in the third region, at the position of $\ket{2,-1}$, is $0.17(7)\%$ throughout. A fit of a sinusoidal oscillation to all points gives a Rabi frequency of $4854(4)$~Hz. Each point is a single measurement. The microwave power was lower than for Fig.~\ref{fig:angle}(b), where the Rabi frequency is $13.8$~kHz and the maximum transfer is $99.85(5)\%$.

\section{Detection and noise}\label{app:detection}
\begin{figure}[tbp]
\centering
\includegraphics[width=\columnwidth]{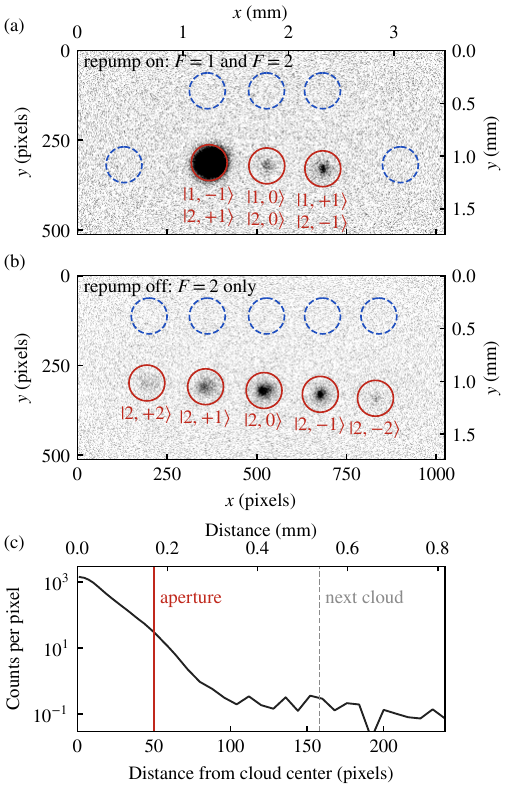}
\caption{Image analysis. (a) Background-subtracted fluorescence image after Stern-Gerlach separation, taken with repump light, which detects the atoms in both hyperfine levels (single measurement of Fig.~\ref{fig:lambda}(a) at $270~\mu$s; the gray scale saturates at $3\%$ of the peak signal). Solid circles: the three apertures in which the signal is summed, labeled with the states they contain; states of $F=1$ and $F=2$ with opposite $m_F$ coincide. Dashed circles: signal-free control apertures used to determine the detection noise. (b) Image taken without repump light, which detects only $F=2$ (mean of three measurements of Fig.~\ref{fig:lowfield}(d) at $280~\mu$s). The five Zeeman states are separated, with $\ket{2,\pm2}$ displaced twice as far as $\ket{2,\pm1}$, and five apertures are used. (c) Azimuthally averaged signal of the populated cloud before the pulse (all atoms in $\ket{1,0}$; mean of two images taken with repump light) as a function of the distance from its center. Solid line: aperture radius. Dashed line: distance to the neighboring clouds. The top and right axes give distances at the atoms ($3.4~\mu$m per pixel).}
\label{fig:detection}
\end{figure}

Figure~\ref{fig:detection}(a) shows a fluorescence image taken after Stern-Gerlach separation. For every image a plane is fitted to the pixels farther than 200 pixels from all three cloud positions and subtracted. The signal $S_i$ of each state is the sum of the counts in a circular aperture of radius 50 pixels centered on the corresponding cloud. One pixel corresponds to $3.4~\mu$m at the atoms, as determined from the free fall of the released cloud [$3.45(7)~\mu$m] and consistent with the $13$-$\mu$m camera pixels and the nominal magnification of $3.8$ \cite{BoguslawskiThesis}, so that the aperture radius is $0.17$~mm. The cloud positions are the intensity centroids averaged over a run; they vary by less than half a pixel (rms) from shot to shot, the clouds are separated by $156$ and $161$ pixels ($0.53$ and $0.55$~mm), and the Stern-Gerlach axis is tilted by $3^\circ$ from the camera rows. The clouds are round, with an rms radius of 16 pixels ($54~\mu$m) along each axis when they hold all the atoms and 12 pixels ($41~\mu$m) when they hold a few percent, so that the aperture extends to more than three rms radii and contains $95\%$ of the signal of a fully populated cloud [Fig.~\ref{fig:detection}(c)]. The fractional populations are $p_i=S_i/(S_1+S_2+S_3)$, which removes the shot-to-shot fluctuation of the total signal ($5\%$ rms). The maximum transfers quoted for Figs.~\ref{fig:lambda} and \ref{fig:benchmark} change by less than $0.1\%$ when the radius is varied between 30 and 70 pixels. This analysis was applied to the raw images of all data shown and of the calibration of the legs of the $\Lambda$ system. For Fig.~\ref{fig:lowfield}, which was taken without repump light, two further apertures are placed on the clouds of $\ket{2,\pm2}$ [Fig.~\ref{fig:detection}(b)], and the signal is converted to atom number with the calibration used at the time of the experiment (43 counts per atom). The clock data of Figs.~\ref{fig:angle}(a) and \ref{fig:null} were also taken without repump light, and their signal is the number of counts in the central aperture. Compared with the image analysis used at the time of the experiment \cite{BoguslawskiThesis}, populations near 0 and 1 differ by up to $0.5\%$ and Rabi frequencies obtained from complete oscillations agree to within $1\%$, while those of the blocked transition near alignment, which are obtained from the initial rise of a population or from a slow oscillation, are $3$--$12\%$ higher in the present analysis.

\emph{Detection noise.} The same sum over five signal-free control apertures [dashed in Fig.~\ref{fig:detection}(a)], which are excluded from the plane fit, has a mean of less than $0.1\%$ of the total signal and fluctuates from shot to shot by $\sigma_d=0.05\%$ of the total signal (rms) for the data of Fig.~\ref{fig:lambda}(a)--(c), and by less in the other two runs, which have a larger signal. Noise of this size in each of the three regions gives an uncertainty $\sigma_d[(1-p)^2+2p^2]^{1/2}$ of a fractional population $p$, that is $0.05\%$ for $p\ll1$ and $0.07\%$ for $p\approx1$.

\emph{Atom shot noise.} The partition of $N$ atoms among the states contributes $[p(1-p)/N]^{1/2}$. For the data of Fig.~\ref{fig:lambda}(a)--(c), $N\approx4\times10^4$, and this is $0.25\%$ at $p=0.5$ and $0.03\%$ at $p=0.996$. The error bars in Figs.~\ref{fig:lambda}(a)--(c) and \ref{fig:benchmark} are the quadrature sum of the two contributions, $0.08\%$ at the maximum transfer.

\emph{Signal in empty regions.} Before the pulse, when all atoms are in $\ket{1,0}$, each of the two outer apertures contains $0.14(4)\%$ of the total signal (mean and standard deviation of ten values from five images taken on the three days). An aperture displaced by the same distance perpendicular to the Stern-Gerlach axis contains $0.06\%$, and the azimuthally averaged signal at that distance [Fig.~\ref{fig:detection}(c)] corresponds to $0.10\%$, so at least half of this signal is the diffuse wing of the populated cloud rather than atoms in other states. We do not subtract it. A measured population close to unity is therefore underestimated by up to $0.3\%$.

\emph{Reproducibility.} In the run of Fig.~\ref{fig:lambda}(a) the pulse lengths up to $180~\mu$s were measured twice, 8 minutes apart. The scatter of a single measurement inferred from these pairs (their rms difference divided by $\sqrt2$) is $0.3\%$ at the turning points of the oscillation ($0$, $90$, $165$ and $180~\mu$s) and $0.6\%$ over all pulse lengths, more than the single-measurement noise above; we attribute the excess to drifts of the microwave powers and of the bias field between the two passes.

\section{Eight-level model}\label{app:model}
The calculations referred to as the eight-level model include all Zeeman states $\ket{F,m}$ of the $5\,^2S_{1/2}$ ground state and the coupling of Eq.~(\ref{eq:H}) between the two hyperfine levels. A microwave field $j$ of frequency $\nu_j$ is written as $\mathbf B_j(t)={\rm Re}\,[\mathbf b_j e^{-2\pi i\nu_jt}]$ with a complex amplitude vector $\mathbf b_j$. In the frame rotating at $\nu_1$ and in the rotating-wave approximation the Hamiltonian is
\begin{align}\label{eq:H8}
\frac{H}{h}={}&\sum_{F,m}\Bigl(\frac{E_{F,m}}{h}-\delta_{F,2}\,\nu_1\Bigr)\ket{F,m}\bra{F,m}\nonumber\\
&+\bigl[V_1+V_2\,e^{-2\pi i(\nu_2-\nu_1)t}+{\rm H.c.}\bigr],\\
V_j={}&\frac{g\mu_B}{2h}\,P_2\,(\mathbf b_j\cdot\mathbf S)\,P_1,\nonumber
\end{align}
where $P_F$ projects onto the hyperfine level $F$. For a field with counter-rotating fraction $\epsilon=B_{\rm blk}/B_{\rm sel}$ whose normal $\hat{\mathbf n}$ makes an angle $\theta$ with the bias field (along $\hat{\mathbf z}$),
\begin{align}\label{eq:b8}
\mathbf b={}&B'\bigl[(c+\epsilon s)(\hat{\mathbf x}+i\hat{\mathbf y})+(s+\epsilon c)(\hat{\mathbf x}-i\hat{\mathbf y})\nonumber\\
&+i(1-\epsilon)\sin\theta\,\hat{\mathbf z}\bigr],
\end{align}
with $c=\cos^2(\theta/2)$ and $s=\sin^2(\theta/2)$, which reduces to Eq.~(\ref{eq:angles}) for $\epsilon=0$ and corresponds to Eq.~(\ref{eq:ellangles}) with $\chi=0$; the orientation of the residual ellipse within its plane has no significant effect on the results of Secs.~\ref{sec:lambda} and \ref{sec:lowfield} and is not varied there. A linearly polarized field at an angle $\beta$ to the bias field has $\mathbf b=B(\sin\beta\,\hat{\mathbf x}+\cos\beta\,\hat{\mathbf z})$.

For the two-field calculations of the $\Lambda$ transition, Eq.~(\ref{eq:H8}) is integrated from the initial state $\ket{1,0}$ with propagators that are constant over steps of at most $0.1~\mu$s, and the results are averaged over the relative phase of the fields, since this phase was not controlled. The level energies are the linear Zeeman shifts for Fig.~\ref{fig:budget}, and the exact eigenvalues of the hyperfine and Zeeman Hamiltonian, which include the quadratic and nuclear Zeeman shifts, for the calculations with the parameters of Fig.~\ref{fig:lambda}. For the single-field data of Fig.~\ref{fig:lowfield} the Hamiltonian is time independent and is diagonalized, with linear Zeeman shifts; the rotation of the spin before detection by an angle $\alpha$ then redistributes the populations $p_m$ of the $F=2$ states according to $p'_m=\sum_{m'}|d^{\,2}_{mm'}(\alpha)|^2p_{m'}$, the coherences between Zeeman states being taken to average out over the Larmor precession. The model neglects the counter-rotating terms (a Bloch-Siegert shift below $0.01$~Hz), couplings within a hyperfine level, decoherence, and interactions between the atoms.

\bibliography{CircPolUwave}

\end{document}